\documentclass[reprint, amsmath, amssymb, aps,pra]{revtex4-2}
\usepackage{xcolor}
\usepackage{xfrac}
\usepackage[
  colorlinks=true,
  linkcolor=blue,
  citecolor=blue,
  urlcolor=blue
]{hyperref}

\usepackage{nicefrac}
\usepackage{mathrsfs}
\usepackage{graphicx}
\usepackage{bm}
\usepackage{orcidlink}
\usepackage{braket}
\usepackage[normalem]{ulem}
\usepackage{dsfont}

\newcommand{\N}{\text{N}}
\newcommand{\Aop}{\mathrm{A}}
\newcommand{\Lop}{\mathscr{L}}

\usepackage{booktabs}

\begin{document}

\title{Dynamics of photon-added cat states}

\author{Jhordan Santiago\,\orcidlink{0009-0001-9265-9827}}
 \email{jhordan.santiago@academico.ufpb.br}
\affiliation{Departamento de Física, Universidade Federal da Paraíba, João Pessoa, 58051-970, Brazil
}

\date{\today}
\begin{abstract}
We introduce time-dependent photon-added cat states subjected to parametric oscillations, using the method of the integrals of motion. We calculate the photon-number distribution, the Mandel $\mathcal{Q}$ parameter, the quadrature squeezing, and the Wigner function. For a resonant drive, the evolution reduces to a squeezing operation of parameter $\tau$ (the ``slow time'') acting on the static state. As a result, the initially sub-Poissonian statistics rapidly become super-Poissonian; however, rotating the state relative to the pump can partially preserve the original sub-Poissonian character, while quadrature squeezing emerges dynamically. Since these states are not quadrature squeezed in the static case, the squeezing generated never exceeds that of a squeezed vacuum with the same $\tau$. Interestingly, Fock components with fewer photons than the number of added photons become populated, and the dynamical photon-added Yurke-Stoler state exhibits oscillations in its photon-number distribution. We also observe that the $\pi$ phase shift of the Wigner function is preserved for an odd number of added photons, while squeezing manifests as a compression of the interference fringes through a time-dependent mapping of the phase space coordinate. Finally, we study the decoherence of the static photon-added cat state in a vacuum reservoir, showing that photon loss attenuates the interference fringes and changes the parity at the origin for certain values.
\end{abstract}
\maketitle
\section{Introduction}
The Klauder-Glauber-Sudarshan coherent state $|\alpha\rangle$ ($\mathscr{D}(\alpha)|0\rangle:=|\alpha\rangle$,
where $\mathscr{D}(\alpha)$ is the Weyl operator acting on the
Hadamard state $|0\rangle$ and $\alpha$ is the complex parameter) resembles a classical electromagnetic oscillator because its $\mathscr{P}$ function is a positive, albeit singular, distribution, given by a Dirac delta centered at \(\alpha\) \cite{Barnett1997,Dodonov2003,GerryKnight2023}. On the contrary,
the cat state $|\alpha\rangle\pm|-\alpha\rangle$ (unnormalized)
\cite{Dodonov1974,Yurke1986} exhibits genuine nonclassicality, as its $\mathscr{P}$ function cannot be interpreted as a nonnegative probability distribution; this nonclassicality can manifest itself through sub-Poisson statistics and quadrature squeezing
\cite{Gerry1997}. Beyond
serving as a  illustration of macroscopic quantum superposition,
cat states have become a important technological resource, for example, their
two-component structure encodes quantum information redundantly against
the dominant photon-loss error, making them a leading
hardware-efficient bosonic qubit for quantum computation and
communication \cite{Vlastakis2013}. Therefore, engineering nonclassicality in such states is not merely
of mathematical interest but a problem of direct technological advance.

Acting with the creation operator on a coherent state gives the
nonclassical state called photon-added coherent state
\cite{Agarwal1991}, whose experimental realization via conditional
measurement on a beam splitter is by now routine
\cite{Zavatta2004,Francis2020}. Applied to a cat state, photon addition
enforces nonclassicality by driving the resulting state into a
sub-Poissonian regime irrespective of the relative phase, at the cost of
losing first-order quadrature squeezing - present in the even and
Yurke-Stoler cat states prior to photon addition - which is, however,
replaced by higher-order, amplitude-squared squeezing
\cite{Santiago2026}. These results, however, are confined to a static
oscillator: the mode frequency is held fixed for all times.
Nevertheless, physical platforms hosting photon-added cat states are
rarely static in practice. In a Paul trap, the confining frequency is
set by the amplitude of a radio-frequency field
\cite{Paul1990,Monroe1996,Castanos1997}; in a cavity with a moving wall,
it follows from the instantaneous boundary condition \cite{dodonov1996cavity,Li2023}. In
either case, once the control parameter is varied after state
preparation, the dynamics is that of a harmonic oscillator with a
time-dependent frequency $\omega(t)$, whose Schr\"odinger equation can be
solved exactly by the invariant operator method
\cite{Lewis1967,Lewis1967a,Lewis1969,Malkin1970a,Malkin1970b,Dodonov1975}, i.e., by constructing a quantum integral of motion that emulates the eigenstate function. For ordinary
photon-added coherent states, this formalism was shown to induce a
dynamical squeezing absent in the static state \cite{Dodonov1998}; and an analogous time-dependent enhancement of
nonclassicality was later
reported for nonlinear (deformed) cat states
\cite{Roy1999}\footnote{It should be mentioned, however, that
photon-added coherent states are, in fact, a specific kind of deformed
coherent states \cite{Sivakumar1999}.}.

There is, however, another way in which the interference pattern of a prepared cat can change. Even at zero temperature, the cavity can lose photons to its environment. This interaction, where the initial state lost their ``coherence'' (in the sense of Glauber \cite{Glauber1963}), is known as decoherence; see Ref. \cite{Gardiner2004} and references therein for details. For an ordinary cat state, the decay of the interference between its two components has been followed directly by reconstructing the field state at successive times \cite{Deleglise2008}. For a photon-added cat this raises a further question, since each lost photon changes the parity on which the central fringe depends.

In this work we study the time-dependent photon-added cat state by means of the operator invariant method and by analyzing the static state in contact with a thermal reservoir. Our aim is therefore  to (i) find closed-form results; (ii) compare
the generated squeezing with that of a squeezed vacuum, for which we
derive a general bound; and (iii) study the properties that are exactly conserved by
the drive and follow their evolution under photon loss. In light of that, the rest of this paper is
organized as follows. In $\S$\ref{sec:construction}, the dynamical
photon-added cat state is constructed by means of the invariant operator
method introduced in Ref. \cite{Malkin1970b}. In
$\S$\ref{dynamicalproperties}, we calculate the photon-number
distribution, the $\mathcal{Q}$ parameter, the quadrature squeezing, and the Wigner
function; a detailed physical analysis is provided for these calculations. $\S$\ref{decoherence} deals with the evolution of the original state interacting with an external reservoir at zero temperature. Finally, $\S$\ref{conclusions} presents our main conclusions.

\section{Dynamical photon-added cat state}\label{sec:construction}
Consider ($\hbar=1$) the static photon-added cat state \cite{Santiago2026}
\begin{align}
|\alpha, -\alpha, m\rangle = \text{N}_m^{-1/2}\big(a^{\dagger m}|\alpha\rangle + e^{i\phi}a^{\dagger m}|-\alpha\rangle\big),
\label{eq:cat_state}
\end{align}
whose normalization is given by
\begin{align}
\text{N}_m = 2m!\Big[ \mathscr{L}_m(-|\alpha|^2) + \mathscr{L}_m(|\alpha|^2)e^{-2|\alpha|^2}\cos\phi \Big],
\label{norm}
\end{align}
where $\mathscr{L}_m(x)$ is the Laguerre polynomial of order $m$ \cite{Gradshteyn2014}, and $\phi$ is the relative phase between the coherent states. 

Note that these states are distinct from superpositions of displaced number states, owing to the noncommutativity of the displacement and photon creation operators. In the limit $\alpha\rightarrow 0$, the state reduces to a number state, whereas in the limit $m\rightarrow 0$, it recovers the cat state. Let us now suppose that the photon-added cat state is prepared at an initial time $t=0$, in any of the aforementioned scenarios, such that the dynamics can be described by a harmonic oscillator with a prescribed frequency $\omega(t)$ for $t>0$. The Hamiltonian for this configuration is 
\begin{align}
\mathrm{H}(t)=\frac{1}{2}\big(p^2+\omega^2(t)q^2\big),
\end{align}
where $q$ and $p$ are the electromagnetic quadratures satisfying
$[q,p]=i\textbf{1}$, and $a=(q+ip)/\sqrt2$. As anticipated above, the associated Schr\"odinger equation
$[i\partial/\partial t -\mathrm{H}(t)]\psi=0$ is solved exactly by the linear
invariant \cite{Malkin1970a,Malkin1970b,Dodonov1975,Dodonov1976,
Dodonov1989,Manko1991}
\begin{align}
\Aop=\frac{i}{\sqrt2}\big(\epsilon(t)p-\dot\epsilon(t)q\big),\label{eqmo}
\end{align}
holding the commutation relation $[\Aop,\Aop^\dagger]=1$; the
$c$-number function $\epsilon(t)$ satisfies the classical equation 
\begin{align}
\ddot\epsilon(t)+\omega^2(t)\epsilon(t)=0,\qquad
\dot\epsilon(t)\,\epsilon^*(t)-\epsilon(t)\,\dot\epsilon^*(t)=2i.
\label{eq:epsilon}
\end{align}

Since $\Aop$ is an integral of motion, the time-dependent coherent state is defined as
\begin{align}
   | \alpha,t\rangle\equiv U(t)|\alpha\rangle,\quad \Aop|\alpha,t\rangle=\alpha|\alpha,t\rangle,\label{eq:c}
\end{align}
 where $U(t)$ is the unitary evolution operator. Hence, the time-dependent photon-added cat state is defined as
 \begin{align}
|\alpha, -\alpha, m;t\rangle = \text{N}_m^{-1/2}\big(\Aop^{\dagger m}|\alpha;t\rangle + e^{i\phi}\Aop^{\dagger m}|-\alpha;t\rangle\big),
\label{eq:catdin}
\end{align}
clearly $\N_m$ stands for all $t$. Now, let us assume that the frequency $\omega(t)$ returns to its
initial value $\omega=1$ at some time $t=T$. Then, if we take the oscillation frequency $\omega(t)$ and the corresponding parameter as
\cite{Dodonov1995,Ansari1996,Roy1999}
\begin{subequations}\label{eq:resonance}
    \begin{align}
        \omega(t)   &= 1+2\gamma\,\cos(2t), \\
        \epsilon(t) &= \cosh\tau\,e^{it}-i\sinh\tau\,e^{-it}, \quad \tau\equiv\gamma t,\quad |\gamma|\ll1,\label{8b}
    \end{align}
\end{subequations}
we have a regime of parametric resonance, in which the modulation frequency of $\omega^2(t)$ is tuned to twice the bare oscillator frequency. Eq. (\ref{8b}) is the solution of Eq. \eqref{eq:epsilon} in the rotating-wave approximation, i.e., up to corrections of order $\gamma$. This is the condition under which a time-dependent boundary or trapping potential couples most efficiently to the field mode, exchanging energy non-oscillatorily rather than merely modulating its phase. \textit{De facto}, the variable $\tau$ plays the role of a squeezing parameter: it grows linearly with $t$ for as long as the resonance condition holds, $0<t\lesssim T$, after which $\omega(t)$ is switched back to $\omega=1$ and $\tau$ is frozen at its final value $\tau_f=\gamma T$. From now on $\tau$ denotes this final value.

We should stress that this time-dependent harmonic oscillator  should not be confused with the one introduced in Ref. \cite{hartley1982}. In the former, the electromagnetic oscillator is constructed in terms of a quadratic invariant operator satisfying the Ermakov-Milne-Pinney equation. In contrast, the present approach relies on a linear invariant operator satisfying the corresponding linear equation of motion, given by Eq. \eqref{eqmo}. 

\section{Dynamical properties}\label{dynamicalproperties}
\subsection{Oscillatory photon-number distribution}\label{sec:stats}
We now turn to the photon-number statistics of the nonstatic
photon-added cat state. The probability of a dynamical photon-added cat state being in the state $|n\rangle$ of the
bare oscillator is
\begin{align}
   P_n(\alpha,-\alpha;m;t)
   =\left|\bra{n}\alpha,-\alpha,m;t\rangle\right|^2, \ n\in\mathds{N}.
\end{align}

This expression is not easy to solve. For simplicity, let us introduce the transition amplitude for the unnormalized photon-added coherent state
\begin{align}
   \psi_n(\alpha,m;t)
   \equiv \bra{n}\Aop^{\dagger m}\ket{\alpha;t}, \label{abc}
\end{align}
the selection rule obeyed by this amplitude follows from the $\mathds{Z}_2$ symmetry. The parity operator $\Pi=e^{i\pi a^\dagger a}$ satisfies
$\Pi\ket{n}=(-1)^n\ket{n}$ and $\Pi\ket{\alpha}=\ket{-\alpha}$. Since
$\Aop^\dagger$ is a linear function of the field quadratures, it is odd under parity,
$\Pi \Aop^\dagger\Pi=-\Aop^\dagger$. In addition, the Hamiltonian is also invariant
under $(q,p)\rightarrow(-q,-p)$, so that $[U(t),\Pi]=0$ and
$\Pi\ket{\alpha;t}=\ket{-\alpha;t}$ for all times. Therefore,
\begin{align}
   \psi_n(-\alpha,m;t)=(-1)^{n+m}\psi_n(\alpha,m;t) .
\end{align}
The transition amplitude of the dynamical photon-added cat state can, therefore, be written
as
\begin{align}
\bra{n}\alpha,-\alpha,m;t\rangle
=\text{N}_m^{-1/2}\psi_n(\alpha,m;t)
\left[1+(-1)^{n+m}e^{i\phi}\right] .
\end{align}
The corresponding probability distribution follows by taking the modulus
squared. In the resonance parametrization, the squared modulus of the amplitude in Eq. \eqref{abc} is \cite{Dodonov1998}
\begin{align}
|\psi_n|^2=
&\frac{
2^{-(m+n)}(\tanh\tau)^{m+n}
}{
\cosh\tau\,n!
}\nonumber\\&\times\exp\!\left[
-|\alpha|^2+\operatorname{Im}(\alpha^2)\tanh\tau
\right]
\nonumber\\[2mm]
&\times
\left|
\sum_{k=0}^{\min(m,n)}
\left(
\frac{2i}{\sinh\tau}
\right)^k
\frac{m!\,n!}
{k!(m-k)!(n-k)!}
\right.
\nonumber\\[2mm]
&\left.
\times
\mathscr{H}_{n-k}\!\left(
\frac{\alpha e^{-i\pi/4}}
{\sqrt{\sinh(2\tau)}}
\right)
\mathscr{H}_{m-k}\!\left(
\frac{\alpha e^{i\pi/4}}
{\sqrt{2\coth\tau}}
\right)
\right|^2,
\label{eq:Psi}
\end{align}
where $\mathscr{H}_j$ is the Hermite polynomial of order $j$ \cite{Gradshteyn2014}. Combining this result with the normalization of the excited cat state, we obtain
\begin{align}
P_n(\alpha,-\alpha,m;t)
&=\frac{2\big[1+(-1)^{n-m}\cos\phi\big]}{\N_m}
|\psi_n|^2.
\label{eq:Pn}
\end{align}

The expression above separates two effects. The
prefactor dictates the parity rule imposed by the coherent superposition and
by the number of added photons: for $\phi=0$ ($\phi=\pi$) only
$n-m$ even (odd) survives, and the two sectors are interchanged when the
parity of $m$ is changed. Meanwhile, the factor $\psi_n(\alpha,m;t)$ describes the
redistribution of population among Fock states induced by the parametric
drive. The modulation therefore does not lift the selection rule; it only
changes the weight of each allowed $n$. Because the evolution is
unitary and preserves parity, this holds for all $t$. Furthermore, the
distribution depends on time only through the slow variable. For $\tau=0$ one has $\Aop^\dagger=a^\dagger$, and
$ a^{\dagger m}|\alpha\rangle$ has no components with $n<m$. For
$\tau>0$ this is no longer true. In our schematization, this process does not involve decoherence, since the state remains pure at all times; what
changes is that photons are added with
respect to the time-dependent mode $\Aop^\dagger$, whereas $n$ is measured
with respect to $ a^\dagger a$. The two are related by a Bogoliubov
transformation,
which is a squeezing transformation and couples Fock states of the same
parity, including $n<m$. Hence the parametric drive populates components
with $n<m$ without violating the parity rule.

\begin{figure}[t]
\centering
\includegraphics[width=\columnwidth]{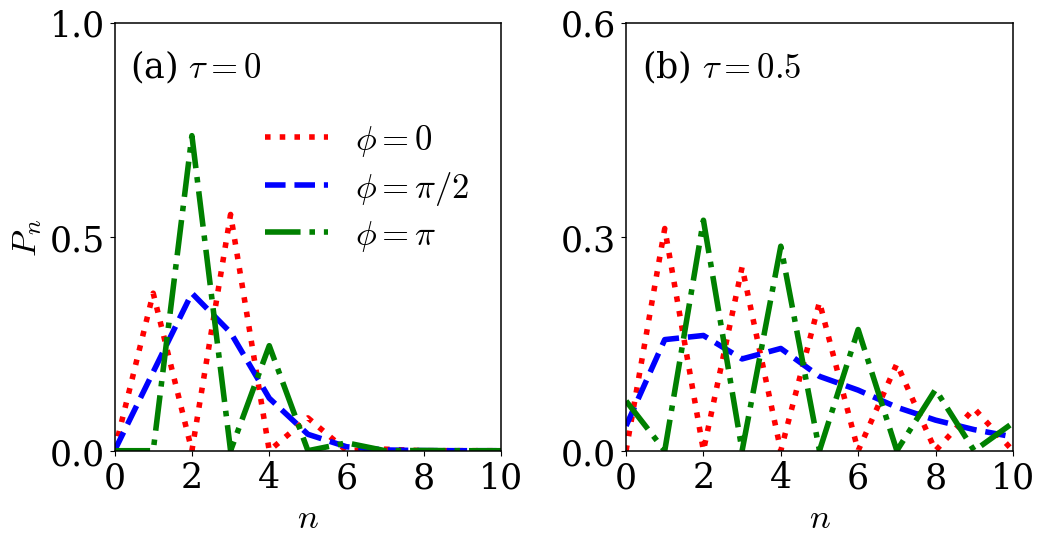}
\caption{Photon-number distribution of the single-photon-added cat state (with $\alpha=1$) for the even, Yurke-Stoler, and odd superpositions: (a) static case and (b) resonant drive with $\tau=0.5$.}
\label{fig:prob}
\end{figure}

In Fig. (\ref{fig:prob}), we plot the photon-number distribution for the time-independent [Fig. \ref{fig:prob}(a)] and time-dependent [Fig. \ref{fig:prob}(b)] single-photon-added cat states with $\alpha=1$ and $\tau=0.5$ in the latter. The parametric evolution introduces properties absent in the static case, such as a non-zero probability for detecting fewer than one photon and an oscillatory profile for the excited Yurke-Stoler state, corresponding to $\phi=\pi/2$, which otherwise yields a displaced Poisson-like distribution.  These oscillations are the Schleich-Wheeler interference in phase space \cite{Schleich1987} and are well-known in quantum optics. Meanwhile, the characteristic even-odd oscillations and the parity inversion induced by single-photon addition - shifting the cat state into opposite Fock parity components - remain evident in both regimes for the even ($\phi=0$) and odd ($\phi=\pi$) cat states. \textit{De facto}, since $m=1$ is odd, the zeros are moved by one unit, reflecting a $\pi$-phase shift of its components. We should emphasize that Yurke-Stoler states, like ordinary coherent states, are generalized coherent states \cite{Titulaer1965,Za,Stoler1971}, characterized by Poisson statistics. Consequemtly, the photon-number distribution of dynamical excited Yurke-Stoler states is identical to that of the dynamical excited coherent states introduced in Ref. \cite{Dodonov1996excited}. Their other properties, however, may differ substantially. In particular, as already established for the corresponding static states, coherent states do not exhibit quadrature squeezing, whereas Yurke-Stoler states can exhibit squeezing for certain parameter values.

\subsection{Super-Poissonian fluctuations}
The fluctuations of the field prepared in a dynamical photon-added
cat state can be studied by means of the $\mathcal{Q}$ parameter \cite{Fano1947,Mandel1979}, which measures
the departure from Poissonian statistics as
\begin{equation}
 \mathcal{ Q}=\frac{\langle (a^\dagger a)^2\rangle-\langle a^\dagger a\rangle^2}
{\langle a^\dagger a\rangle},
\label{eq:Qdef}
\end{equation}
with $ \mathcal{ Q}<1$ ($ \mathcal{ Q}>1$) for sub- (super-)Poissonian statistics. In the static
case the photon-added cat states are sub-Poissonian for all $\phi$
\cite{Santiago2026}. Because the operator $\Aop$ is a quantum invariant, the
calculation of mean values of the type $\langle a^{\dagger}a\rangle$,
$\langle a\rangle$, among others, is reduced to the calculation of
$\langle \Aop^{\dagger}\Aop\rangle$, $\langle \Aop\rangle$, etc (which are equal to the static mean values) and the chosen oscillation law. The mean dynamical first and second moments are
\begin{equation}
\langle a^{\dagger}a\rangle=
\cosh(2\tau)\,\langle \Aop^{\dagger}\Aop\rangle+\sinh^{2}\tau
-\sinh(2\tau)\,\mathrm{Im}\langle \Aop^{2}\rangle,
\label{eq:na}
\end{equation}
\begin{align}
\langle a^{\dagger2}a^{2}\rangle=\;&
\frac{3\cosh^{2}(2\tau)-1}{2}\,\langle \Aop^{\dagger2}\Aop^{2}\rangle\nonumber\\&
+\Big(3\cosh^{2}(2\tau)-2\cosh(2\tau)-1\Big)\langle \Aop^{\dagger}\Aop\rangle
\notag\\
&+\frac{\big(\cosh(2\tau)-1\big)\big(3\cosh(2\tau)-1\big)}{4}
\nonumber\\&-2\cosh(2\tau)\sinh(2\tau)\,\mathrm{Im}\langle \Aop^{\dagger}\Aop^{3}\rangle
\notag\\
&-\sinh(2\tau)\big(3\cosh(2\tau)-2\big)\,\mathrm{Im}\langle \Aop^{2}\rangle
\nonumber\\&-\frac{\sinh^{2}(2\tau)}{2}\,\mathrm{Re}\langle \Aop^{4}\rangle.
\label{eq:na2}
\end{align}
 
\begin{figure*}[t]
\centering
\includegraphics[width=.88\textwidth]{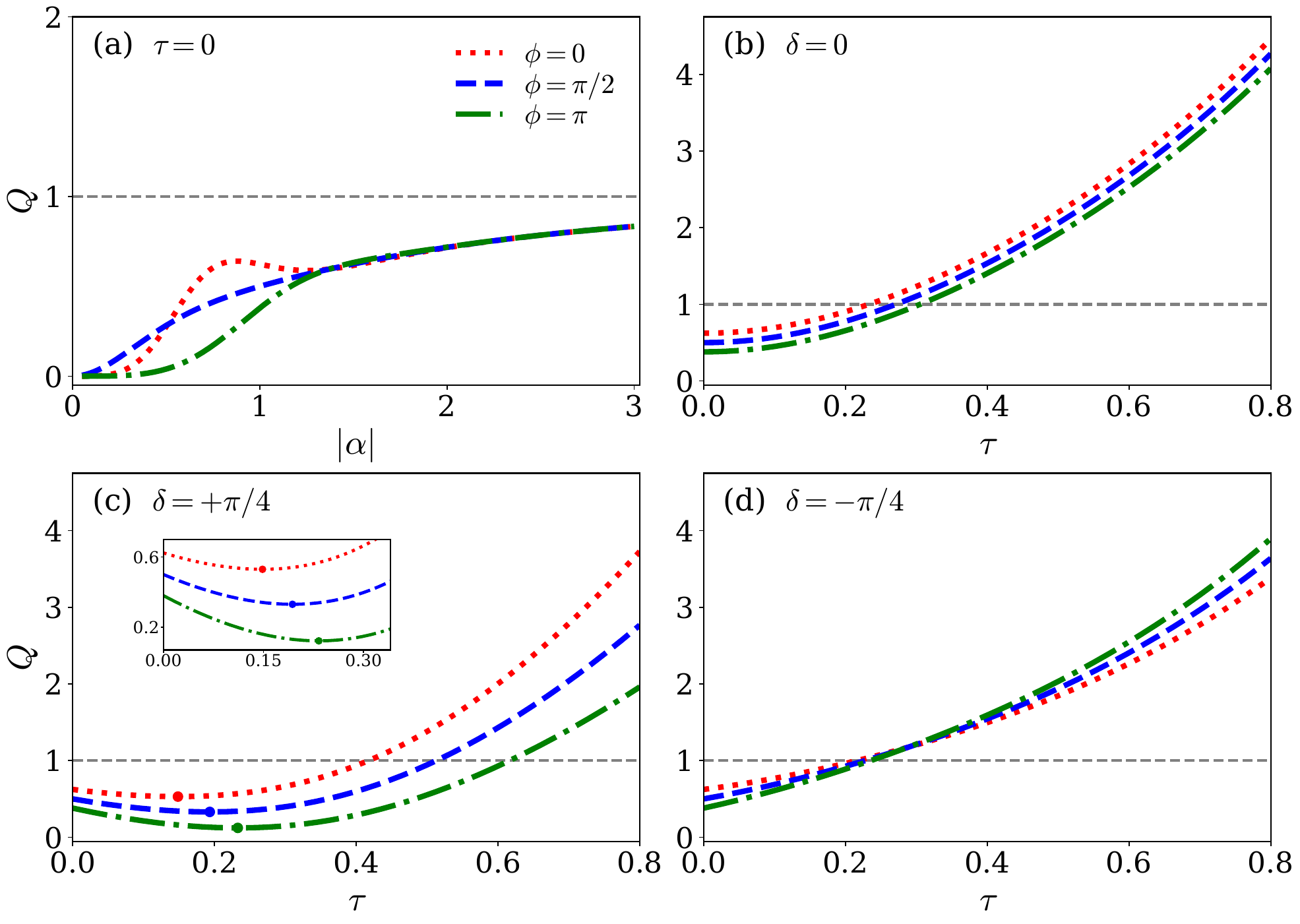}
\caption{The $\mathcal Q$ parameter of the cat state with one photon injected into it. (a) Static state as a function of $|\alpha|$. (b)-(d) Resonant drive at $|\alpha|=1$ with $\delta=\arg\alpha=0,+\pi/4,-\pi/4$, respectively. The internal phases $\phi=0,\pi/2,\pi$ correspond to the even (red dotted), Yurke-Stoler (blue dashed), and odd (green dot-dashed) superpositions. The horizontal line gives the Poisson value. The dots and inset in (c) show the three minima.}
\label{fig:Qmandel}
\end{figure*}

 By applying anti-normal reordering and using proper algebra \cite{Santiago2025}, we have
 \begin{subequations}
\begin{align}
\langle \Aop\rangle&=-\,i\,\frac{2\,m!\,\alpha\,e^{-2|\alpha|^2}\,\Lop_{m}^{(1)}(|\alpha|^2)\sin\phi}{\N_m},
\label{eq:A1}\\
\langle \Aop^{p}\rangle&=\alpha^{p}\,
\frac{\Lop_{m}^{(p)}(-|\alpha|^2)+e^{-2|\alpha|^2}\cos\phi\,\Lop_{m}^{(p)}(|\alpha|^2)}
{\Lop_{m}(-|\alpha|^2)+e^{-2|\alpha|^2}\cos\phi\,\Lop_{m}(|\alpha|^2)}
\label{eq:A2}\\
\langle \Aop^{\dagger}\Aop^{3}\rangle&=\frac{\alpha^{2}}{\Lop_{m}(-|\alpha|^2)+e^{-2|\alpha|^2}\cos\phi\,\Lop_{m}(|\alpha|^2)}\nonumber\\&\times\Big\{3\big[\Lop_{m-1}^{(3)}(-|\alpha|^2)+e^{-2|\alpha|^2}\cos\phi\,\Lop_{m-1}^{(3)}(|\alpha|^2)\big]\nonumber\\&\quad \ 
+|\alpha|^2\big[\Lop_{m}^{(4)}(-|\alpha|^2)\nonumber\\
&\quad\ -e^{-2|\alpha|^2}\cos\phi\,\Lop_{m}^{(4)}(|\alpha|^2)\big]\Big\},
\label{eq:AdA3}\\
\left\langle \Aop^{\dagger z}\Aop^z\right\rangle
&=
\frac{1}{\N_m}
\sum_{k=0}^{z}
(-1)^k k!
\binom{z}{k}^{2}
\N_{m+z-k},
\label{eq:Adx}
\end{align}\label{eq18}
\end{subequations}\hspace{-0.2cm}where $p$ is an even number and $z\in\mathds{N}^*$. To illustrate the sub- to super-Poisson statistics in
the parametric resonance, we plot in Fig.~\ref{fig:Qmandel} the static [panel (a)] and driven [panels (b)-(d)]
single-photon-added cat state. For the static case, for every $|\alpha|$
and every $\phi$ we find $Q<1$: the static state is sub-Poissonian
throughout, aligned with the findings of
Ref. \cite{Santiago2026}. Two limits organize the three curves. As
$|\alpha|\to0$ the cat superposition becomes nearly irrelevant to the
single added photon and the state reduces to a Fock state ($|1\rangle$ for $\phi=0,\pi/2$ and $|2\rangle$ for $\phi=\pi$, since the odd cat $\propto\alpha|1\rangle$ for small $\alpha$), for which $Q=0$
- the deepest sub-Poissonian
value allowed by quantum mechanics - independently of $\phi$. As
$|\alpha|$ grows past $\sim 1$, the overlap $\langle\alpha|-\alpha
\rangle=e^{-2|\alpha|^{2}}$ between the two coherent components becomes
negligible, the cat structure is washed out, and all three curves merge
onto the single, $\phi$-independent value of the ordinary photon-added
coherent state \cite{Agarwal1991}. At $|\alpha|=1$, the relative phase sets the ordering: for $m=1$ the odd cat ($\phi=\pi$) is the most robustly
sub-Poissonian and the even cat ($\phi=0$) the least, with the
Yurke-Stoler state lying in between.

The parametric drive changes this picture qualitatively
[Fig. \ref{fig:Qmandel}(b)], obtained from Eqs. \eqref{eq:na}-\eqref{eq:na2}, setting $|\alpha|=1$. Starting from the static values of
Fig. \ref{fig:Qmandel}(a), $\mathcal{Q}$ increases monotonically in the range explored and
crosses 1 - the field turns super-Poissonian - growing without bound for larger $\tau$. The order in which the three phases cross over -
$\phi=0$ first, $\phi=\pi$ last - mirrors their static ordering in
Fig. \ref{fig:Qmandel}(a): the state that starts out least sub-Poissonian
requires the smallest amount of parametric squeezing to be driven into
the super-Poissonian regime, while the most deeply sub-Poissonian one is
correspondingly more resilient. Of course, the curves in panel (b) were obtained for real $\alpha$, i.e., $\delta\equiv\arg\alpha=0$. In Fig.~\ref{fig:Qmandel}(c), we rotate the prepared state by $45^\circ$ with respect to the pump, taking $\alpha=e^{i\pi/4}$ at the same $m=1$. The internal phase $\phi$ is held fixed. The terms proportional to $\mathrm{Im}\langle\Aop^2\rangle$ and $\mathrm{Im}\langle\Aop^\dagger\Aop^3\rangle$ now contribute already to first order in $\tau$. Interestingly, the drive initially makes all three states more sub-Poissonian. The effect is most pronounced for the photon-added odd cat, for which $\mathcal Q$ falls from $0.380$ to $0.122$ at $\tau\simeq0.233$. The even and Yurke-Stoler cats reach minima of $0.530$ and $0.330$, respectively. The minima are marked in panel (c). Upon reversing the rotation, $\delta=-\pi/4$, the three curves in panel (d) rise immediately. For the odd cat, for example, the crossing of $\mathcal Q=1$ moves from $\tau=0.616$ in panel (c) to $\tau=0.236$ in panel (d).

The angle between the prepared cat and the pump is experimentally tunable. One can keep the cat preparation fixed and change the optical path of the pump with a piezoelectric mirror. Cialdi et al. \cite{Cialdi2021} used this method in a degenerate optical parametric oscillator, deriving the signal for phase stabilization from the light reflected by the cavity. To identify the two orientations considered here, one can first send in a weak coherent reference with the phase of $\alpha$ and scan the pump phase at fixed pump power. The minimum and maximum transmitted coherent amplitudes identify deamplification and amplification along the reference direction. The same settings can then be used with the prepared cats. For a pump phase offset $\chi$, the mean output amplitude of the reference is $\alpha_{\rm ref}\cosh\tau-i e^{i\chi}\alpha_{\rm ref}^*\sinh\tau$. Writing $\arg\alpha_{\rm ref}=\delta$, its coherent intensity gain is
\begin{equation}
 G_{\rm ref}=\cosh(2\tau)-\sinh(2\tau)\sin(2\delta-\chi).
 \label{eq:pumpgain}
\end{equation}
The same phase combination enters the photon statistics through the two-photon terms in Eqs.~\eqref{eq:na} and \eqref{eq:na2}. Thus at real $\alpha$, the minimum gain ($\chi=-\pi/2$) selects panel (c) and the maximum gain ($\chi=+\pi/2$) selects panel (d). 

\subsection{Emergence of quadrature squeezing}\label{sec:squeezing}
Squeezed states were introduced as a class of minimum-dispersion states characterized by a reduction in the noise fluctuations of one electromagnetic-field quadrature, accompanied by a corresponding increase in the fluctuations of the interrelated quadrature, such that the Heisenberg relation remains saturated \cite{Kennard1927,Yuen1976,Brauer2025};  for details see Ref. \cite{Dodonov2002} and references therein. Although static cat states can exhibit squeezing for certain choices of parameters, photon addition destroys this property globally \cite{Santiago2026}. One possible explanation for this behavior is the modification of the photon-number distribution in the Fock basis; by suppressing first-order squeezing, which is governed by up to second-order mean values, photon addition gives rise to second-order amplitude-squared squeezing \cite{Hillery1987a,Hillery1987b}. In light of this observation, the goal of this subsection is to investigate how the squeezing properties evolve in a field prepared in a photon-added cat state and subsequently subjected to the parametric oscillation discussed in $\S$\ref{sec:construction}. This is not merely a matter of mathematical curiosity, since squeezed light has been directly employed to enhance metrological sensitivity. A prominent example is its use by the LIGO-Virgo Collaboration to improve the sensitivity of gravitational-wave detectors and thereby facilitate the detection of astrophysical events \cite{paa,pbb}.

Let us define the electromagnetic field quadrature 
\begin{align}
   x_\theta=\frac{ae^{i\theta}+a^\dagger e^{-i\theta}}{2},
\end{align}
where $\theta$ is an angle rotation in phase space; the condition for squeezing is $(\Delta x_\theta)^2=\langle x_\theta^2\rangle-\langle x_\theta\rangle^2<\nicefrac{1}{4}$. Using $
w=\nicefrac12[\cosh\tau\,e^{i(\theta-t)}+i\sinh\tau\,e^{-i(\theta-t)}]$, the dynamical mean and second moment are
\begin{subequations}
\begin{align}
    \langle x_\theta\rangle&=2\Re[w\langle \Aop \rangle],\\
    \langle x_\theta^2\rangle&= 2\Re\left[w^2\langle \Aop^2\rangle\right]
    + |w|^2\big(2\langle \Aop^\dagger\Aop\rangle+1\big),
\end{align}
\end{subequations}
where these quantities are easily computed from Eq. \eqref{eq18}.

\begin{figure*}[t]
\centering
\includegraphics[width=.88\textwidth]{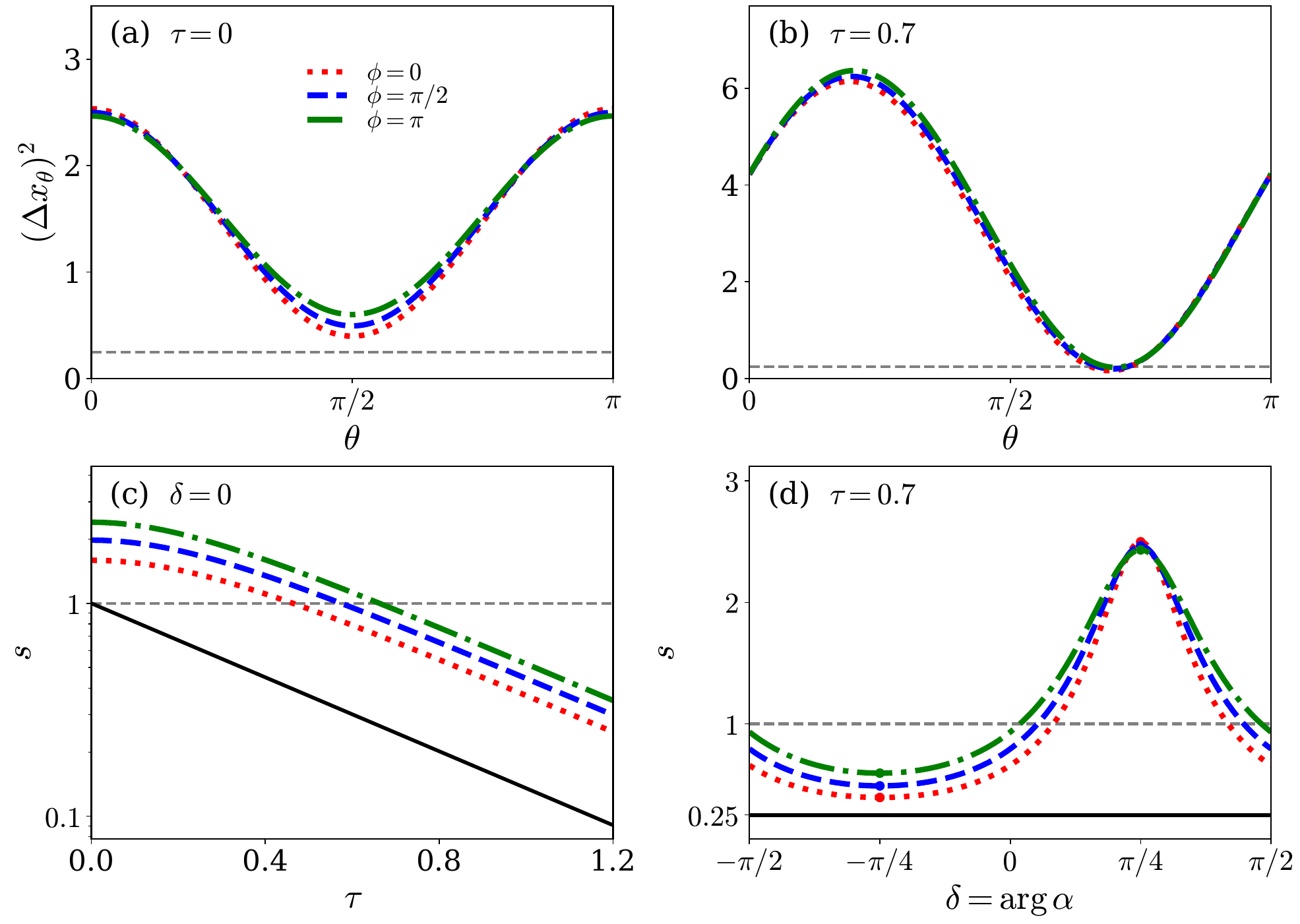}
\caption{Quadrature noise at $m=|\alpha|=1$ for the same three superpositions as in Fig.~\ref{fig:Qmandel}. In Figs. 3(a)-(b) we have the quadrature variance versus readout angle $\theta$ for real $\alpha$, at $\tau=0$ and $0.7$, respectively. The gray line is the vacuum variance $1/4$. (c) Optimized noise $s=4\min_\theta(\Delta x_\theta)^2$ versus $\tau$ for real $\alpha$. (d) $s$ versus preparation angle $\delta=\arg\alpha$ at fixed $\tau=0.7$. The dots mark $\delta=\pm\pi/4$. In panels (c) and (d) the black line gives the squeezed-vacuum value $e^{-2\tau}$ and gray marks $s=1$.}
\label{fig:squeeze}
\end{figure*}

In the parametric resonance, Fig. (\ref{fig:squeeze}) shows the quadrature
variance $(\Delta x_\theta)^2$ as a function of $\theta$ at $t=0$ for the
single-photon-added cat state (with $\alpha=1$), comparing the static
case [$\tau=0$, panel (a)] to the parametric resonant case [$\tau=0.7$,
panel (b)]. Recovering the result in Ref. \cite{Santiago2026}, at $\tau=0$ the state never
squeezes - photon addition destroys this property in the static configuration. Once the parametric drive is switched on, this is
no longer true: at $\tau=0.7$, with no other parameter changed, all
three superpositions dip below $1/4$, squeezing
in the photon-added cat state is therefore not merely modified but
created by the dynamics, as already known for photon-added coherent states
\cite{Dodonov1998}. The ordering in $\phi$ is preserved by the drive -
the even cat remains the most deeply squeezed and the odd cat the
least, mirroring their ordering in Fig. \ref{fig:Qmandel}(a) for the
photon statistics - which suggests that the same phase-dependent
redistribution of Fock-state population responsible for the $(m-n)$
parity selection rule also controls how efficiently each superposition
converts parametric driving into quadrature squeezing. The optimal
angle itself shifts from $\theta=\pi/2$ at $\tau=0$ to
$\theta\approx0.7\pi$ (and its mirror $\theta+\pi$) at $\tau=0.7$ and $t=0$;
for $t\neq0$ it follows $\theta_{\rm opt}(t)=\theta_{\rm opt}(0)+t$, because $w$ depends on $\theta-t$.

On the other hand, Fig. \ref{fig:squeeze}(c) compares the minimum quadrature variance
$s(\tau)$ of a dynamical photon-added cat state with that of a squeezed
vacuum at the same squeezing parameter $\tau$. To understand this
comparison, consider a measurement of the quadrature $x_\theta$ after
the squeezing operation, the corresponding
quantity is
\begin{align}
    S^\dagger(i\tau)x_\theta S(i\tau)=rx_{\theta'},
\end{align}
with $\theta'$ being the quadrature angle in the initial state that
corresponds to the measurement angle $\theta$ in the final state.
Both $\theta'$ and the scale factor $r$ depend on $\theta$ and $\tau$,
with $e^{-\tau}\leq r\leq e^{\tau}$ for $\tau\geq0$.
The measured variance is therefore $r^2$ times the initial variance
of $x_{\theta'}$. Since the initial variance at every angle is at
least $s(0)/4$, minimizing over the measurement angle gives
\begin{equation}
s(\tau)\geq e^{-2\tau}s(0)\geq e^{-2\tau}.
\label{eq:bound}
\end{equation}
The second inequality follows from $s(0)\geq1$ for the photon-added
cat states considered here, in units of the vacuum quadrature
variance~\cite{Santiago2026}. A squeezed vacuum attains the lower
bound $e^{-2\tau}$. Photon-added coherent states can already exhibit
quadrature squeezing before the dynamical evolution~\cite{Dodonov1998}.
When the squeezing operation compresses their initially squeezed
quadrature, its variance can fall below $e^{-2\tau}$.

At $\tau=0.7$, Fig.~\ref{fig:squeeze}(c) gives $s=0.66$, $0.79$, and
$0.93$ for $\phi=0$, $\pi/2$, and $\pi$, respectively. These variances
are approximately $2.7$, $3.2$, and $3.8$ times the squeezed-vacuum
value $e^{-1.4}\simeq0.247$. At the same $\tau$, the squeezed
one-photon state $S(i\tau)|1\rangle$ has minimum variance
$3e^{-1.4}\simeq0.74$, between the values for the photon-added even
and Yurke-Stoler cat states. All three photon-added cat states thus
exhibit quadrature squeezing under the drive. For sensing protocols
that seek to minimize quadrature noise, a squeezed vacuum achieves
the lowest variance in this comparison using the same squeezing
strength and requires neither cat-state preparation nor photon addition.

In contrast, in Fig.~\ref{fig:squeeze}(d) we keep the drive strength fixed and vary the preparation angle $\delta$ while minimizing over the readout angle $\theta$ at each point. For $\alpha=e^{-i\pi/4}$ the pump compresses the initially quieter quadrature, giving $s(\tau)=e^{-2\tau}s(0)$ for all three preparations at $m=1$. At $\tau=0.7$ we then obtain $s=0.393$, $0.489$, and $0.593$ for the even, Yurke-Stoler, and odd cats, respectively. At the other set of dots, $\delta=+\pi/4$, the corresponding values are $2.499$, $2.466$, and $2.433$, all above the vacuum level. This is the same orientation for which Fig.~\ref{fig:Qmandel}(c) shows the drop in number noise at small $\tau$. Thus the orientation which initially favors sub-Poisson statistics is the same one that gives the smallest quadrature squeezing, just as in the static case.

\subsection{Deformed interference fringes in the Wigner function}\label{sec:wigner}
\begin{figure*}[t]
 \centering
 \includegraphics[width=0.82\textwidth]{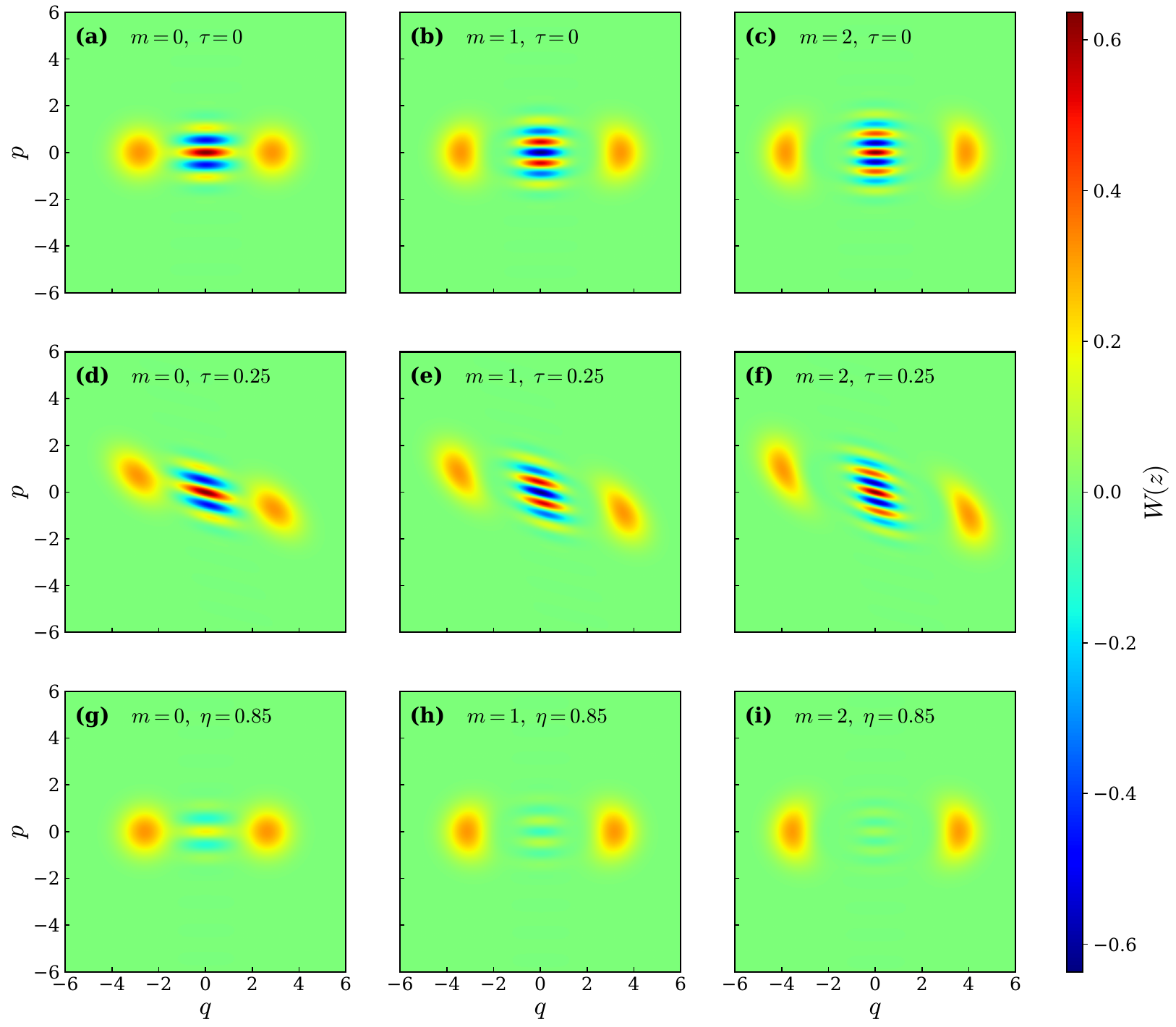}
 \caption{Wigner function of the photon-added even cat for $\alpha=2$ and $m=0,1,2$ (columns). Panels (a)-(c) give the prepared states. Panels (d)-(f) show the same states after a resonant drive with $\tau=0.25$ at zero readout phase. Panels (g)-(i) show the prepared states after photon loss into a vacuum reservoir with $\eta=0.85$ and the drive off. All panels use the same color scale and $z=(q+ip)/\sqrt{2}$ as the laboratory phase-space coordinate.}
 \label{fig:wigner-function}
\end{figure*}

The phase space formulation of quantum mechanics provides an alternative to the conventional Hilbert space formulation, allowing quantum states and their dynamics to be described in terms of phase space functions and the Moyal product. In quantum optics, the Wigner function is one of the most widely used phase space representations, as it provides an intuitive means of visualizing and characterizing nonclassicality, particularly the interference structure of quantum states \cite{Kenfack2004}. For the static photon-added cat state, the Wigner function can be written as \cite{Agarwal1970}
\begin{align}
W(z) = \text{N}_m^{-1}
\Big\{
W_{++} + W_{-}
+2\Re\big[e^{-i\phi} W_{+-}\big]
\Big\},
\label{3.1}
\end{align}
where the first two terms describe the contributions from the unnormalized photon-added coherent states $a^{\dagger m}|\pm\alpha\rangle$ \cite{Agarwal1991},
\begin{align}
W_{\pm\pm}(z)=\frac{2}{\pi}\,m!\,(-1)^m\,\mathscr{L}_m\big(|2z\mp\alpha|^2\big)\,e^{-2|z\mp\alpha|^2},
\end{align}
whereas the third term accounts for their quantum interference
\begin{align}
W_{+-}
&=\frac{2}{\pi}\,m!\,(-1)^m\,
e^{2|z|^2-|\alpha|^2}\,
e^{-(2z^*+\alpha^*)(2z-\alpha)}
\nonumber\\
&\quad\times
\mathscr{L}_m\left[
(2z^*+\alpha^*)(2z-\alpha)
\right].
\label{3.2}
\end{align}

For the dynamical state the evolution is generated by a quadratic Hamiltonian, so the Wigner function is transported along the corresponding linear canonical map: $W(q,p;t)$ is given by the static expression above evaluated at the transformed coordinate $z(q,p;t)$. This coordinate is the $c$-number counterpart of $\Aop$,
\begin{align}
z=\frac{i(\epsilon p-\dot{\epsilon}q)}{\sqrt{2}}.
\end{align}
In the resonant parametrization, this expression takes the form
\begin{align}
z=\frac{\rho\cosh\tau+i\rho^*\sinh\tau}{\sqrt{2}},
\end{align}
where $
\rho=(q+ip)e^{it}$.

Thus, the time dependence enters the Wigner function through a transformation of the $z$-coordinate. In particular, the hyperbolic functions in this transformation set the dynamical deformation associated with parametric resonance. Consequently, while the parity-inversion structure inherited from the static photon-added cat states is preserved, the interference fringes undergo a dynamical squeezing in phase space.

Fig. \ref{fig:wigner-function} illustrates these properties for $\alpha=2$ and the even superposition ($\phi=0$). In the static case [panels (a)-(c)], the two lobes sit symmetrically along the $q$ axis, separated by the familiar interference fringes. Once the parametric resonance is switched on [panels (d)-(f), $\tau=0.25$], the whole pattern is squeezed along a tilted axis. For real $\alpha$ and at zero readout phase, the centers of the Gaussian envelopes are carried to $q=\pm\sqrt{2}\alpha\cosh\tau$, $p=\mp\sqrt{2}\alpha\sinh\tau$. The fringes are compressed along one direction and spread along the other.

The parity inversion structure survives this deformation exactly. Since the origin is a fixed point of the linear map, the central fringe is positive for $m=0$, negative for $m=1$, and positive again for $m=2$, with the same value in each of the first two rows. Furthermore, the map has unit Jacobian, so the integrated Wigner negativity is conserved.

\section{Decoherence by contact with a reservoir}\label{decoherence}
We now return to the initial photon-added cat state and keep the
parametric drive off. The evolution of
the field in a zero-temperature reservoir is governed by the
Markovian master equation in the Lindblad form \cite{Gardiner2004}
\begin{equation}
    \frac{\mathrm{d}\rho}{\mathrm{d}t}
    = \kappa\left(
        a\rho a^\dagger
        -\frac{1}{2}\{a^\dagger a,\rho\}
      \right),
    \qquad \eta=e^{-\kappa t},
    \label{eq:lossMaster}
\end{equation}
where $\kappa$ is the photon-number decay rate and $\eta$ is the
survival probability of each photon. If $W_0$ denotes the initial
Wigner function, the solution for $0\leq\eta<1$ is
\begin{equation}
    W_\eta(z)=\frac{2}{\pi(1-\eta)}
    \int \mathrm{d}^2w\,
    e^{-2|z-\sqrt{\eta}\,w|^2/(1-\eta)}W_0(w).
    \label{eq:lossW}
\end{equation}
For $m=0$, the interference term acquires the factor
$e^{-2(1-\eta)|\alpha|^2}$ relative to the interference term of
the two branches with attenuated amplitudes $\pm\sqrt{\eta}\,\alpha$.
For $m>0$, photon loss also modifies the Laguerre polynomial.

We obtained Figs. \ref{fig:wigner-function}(g)-(i) by applying Eq. \eqref{eq:lossW} to
the initial states in Figs. \ref{fig:wigner-function}(a)-(c), respectively, with
$\eta=0.85$. At the origin, the Wigner function can also be
calculated directly from the initial photon-number distribution.
Given $n$ initial photons, the number of surviving photons follows
a binomial distribution, so the conditional mean parity is
$[(1-\eta)-\eta]^n=(1-2\eta)^n$. Hence
\begin{equation}
    W_\eta(0)=\frac{2}{\pi}
    \sum_{n=0}^{\infty}P_n(0)(1-2\eta)^n.
    \label{eq:parity}
\end{equation}

For the initially even cat with $\alpha=2$ and $m=0,1,2$, the
values of the Wigner function at the origin are initially
$+2/\pi$, $-2/\pi$, and $+2/\pi$, respectively. These values
remain unchanged under the resonant drive in Figs. \ref{fig:wigner-function}(d)-4(f).
After photon loss, they become $0.19239$, $-0.10185$, and
$0.05813$, respectively. Thus, losing only $15\%$ of the mean
photon number substantially reduces the contrast of the central
fringe in all three cases, with no change of sign at this
transmission.

For an odd-parity input, only odd values of $n$ contribute to
Eq.~\eqref{eq:parity}. The Wigner function at the origin therefore
changes sign as $\eta$ passes through $1/2$. For an even-parity
input, it remains nonnegative throughout the evolution.

For an initial eigenstate of the parity operator $\Pi$ with
eigenvalue $\lambda$, Eq.~\eqref{eq:lossMaster} gives
\begin{align}
    \left.\frac{\mathrm{d}\langle\Pi\rangle}{\mathrm{d}t}\right|_{t=0}
    =-2\kappa\lambda\langle a^\dagger a\rangle_0.
\end{align}
The initial mean photon numbers in Fig. \ref{fig:wigner-function} are $3.9973$, $5.8015$,
and $7.4117$ for $m=0,1,2$, respectively. The increase in the
initial mean photon number thus accounts for the steeper initial
decay of the parity magnitude as more photons are added.

Photon counting provides a further distinction between the two
processes. Under photon loss alone, the $\mathcal{Q}$ parameter obeys
$\mathcal{Q}_\eta=1+\eta(\mathcal{Q}_0-1)$ for $\eta>0$, where $\mathcal Q_0$ denotes the
initial $\mathcal Q$ parameter. A sub-Poissonian input therefore approaches
the Poisson level from below as $\eta\to0$. At zero transmission,
the output is the vacuum and the $\mathcal{Q}$ parameter is undefined.

\section{Final Remarks}\label{conclusions}

\textit{In summa}, by constructing the time-dependent harmonic oscillator
algebra from the linear invariant operator introduced in
Ref. \cite{Malkin1970b}, we have characterized the dynamical photon-added cat state, in which the photons are added before a parametric drive acts. The photon-number distribution retains the $\pi$-phase-shift parity
structure characteristic of the static excited even and odd cat states,
while the Yurke-Stoler superposition additionally develops an
oscillatory profile absent in the static case, just as the coherent state does. The
parametric drive populates Fock components with fewer photons than the
number added, $n<m$, which the static selection rule
forbids; the same mechanism takes the statistics from sub- to super-Poissonian and generates
quadrature squeezing, a property photon
addition destroys in the static state. We showed that this squeezing is bounded by $s(\tau)\ge e^{-2\tau}s(0)$, so it never exceeds that of a squeezed vacuum with the same $\tau$. Meanwhile, the drive preserves the parity selection rule, the parity expectation value, and the Wigner negativity. However, the dynamics induce a time-dependent mapping of the phase space coordinates, through which squeezing manifests itself as a compression of the interference fringes. The photon statistics also depend on the phase of the prepared cat relative to the pump. In particular, a $+45^\circ$ rotation can first reduce the photon-number noise, whereas the opposite rotation gives the smallest quadrature variance for the three preparations studied here. Finally, when the static cat is coupled to a vacuum reservoir, photon loss reduces the contrast of the interference fringes. The magnitude of the central parity, conserved under the drive, now falls at an initial rate set by the mean photon number.\\ 
\\
\textbf{\textit{Acknowledgments.}} The author thanks the Paraíba State Research Foundation (FAPESQ-PB) for the financial support provided under grant 543/2026.
\nocite{Sivakumar1999}
\bibliography{ref}

@book{Barnett1997,
  title={Methods in Theoretical Quantum Optics},
  author={Barnett, S. and Radmore, P.M.},
  isbn={9780198563617},
  lccn={97013764},
  series={Oxford Series in Optical and Imaging Sciences},
  url={https://books.google.com.br/books?id=Gw4sxyr6UhMC},
  year={2002},
  publisher={Clarendon Press}
}

@book{Dodonov2003,
  author    = {Dodonov, V. V. and Man'ko, V. I.},
  title     = {Theory of Nonclassical States of Light},
  edition   = {1st},
  publisher = {CRC Press},
  year      = {2003},
  doi       = {10.1201/9781482288223},
  isbn      = {9781482288223}
}

@article{Kennard1927,
  author  = {Kennard, E. H.},
  title   = {Zur Quantenmechanik einfacher Bewegungstypen},
  journal = {Z. Phys.},
  volume  = {44},
  pages   = {326--352},
  year    = {1927},
  url     = {https://doi.org/10.1007/BF01391200}
}

@article{Dodonov2002,
  author  = {Dodonov, V. V.},
  title   = {Nonclassical states in quantum optics: a {`squeezed'} review of the first 75 years},
  journal = {J.  Opt. B: Quant. Semiclass. Opt.},
  volume  = {4},
  number  = {1},
  pages   = {R1},
  year    = {2002},
  doi     = {10.1088/1464-4266/4/1/201},
  url     = {https://doi.org/10.1088/1464-4266/4/1/201}
}

@article{Yuen1976,
  title = {Two-photon coherent states of the radiation field},
  author = {Yuen, Horace P.},
  journal = {Phys. Rev. A},
  volume = {13},
  issue = {6},
  pages = {2226--2243},
  numpages = {0},
  year = {1976},
  month = {Jun},
  publisher = {American Physical Society},
  doi = {10.1103/PhysRevA.13.2226},
  url = {https://link.aps.org/doi/10.1103/PhysRevA.13.2226}
}

@article{Francis2020,
  title = {Photon-added coherent states using the continuous-mode formalism},
  author = {Francis, J. T. and Tame, M. S.},
  journal = {Phys. Rev. A},
  volume = {102},
  issue = {4},
  pages = {043709},
  numpages = {15},
  year = {2020},
  month = {Oct},
  publisher = {American Physical Society},
  doi = {10.1103/PhysRevA.102.043709},
  url = {https://link.aps.org/doi/10.1103/PhysRevA.102.043709}
}

@article{Glauber1963,
  title = {Coherent and Incoherent States of the Radiation Field},
  author = {Glauber, Roy J.},
  journal = {Phys. Rev.},
  volume = {131},
  issue = {6},
  pages = {2766--2788},
  numpages = {0},
  year = {1963},
  month = {Sep},
  publisher = {American Physical Society},
  doi = {10.1103/PhysRev.131.2766},
  url = {https://link.aps.org/doi/10.1103/PhysRev.131.2766}
}

@article{Roy1999,
title = {Time dependent nonclassical properties of even and odd nonlinear coherent states},
journal = {Physics Letters A},
volume = {263},
number = {1},
pages = {48-52},
year = {1999},
issn = {0375-9601},
url = {https://www.sciencedirect.com/science/article/pii/S0375960199006933},
author = {B. Roy and P. Roy}
}

@article{Lewis1967,
  title = {Classical and Quantum Systems with Time-Dependent Harmonic-Oscillator-Type Hamiltonians},
  author = {Lewis, H. R.},
  journal = {Phys. Rev. Lett.},
  volume = {18},
  issue = {13},
  pages = {510--512},
  numpages = {0},
  year = {1967},
  month = {Mar},
  publisher = {American Physical Society},
  doi = {10.1103/PhysRevLett.18.510},
  url = {https://link.aps.org/doi/10.1103/PhysRevLett.18.510}
}

@article{Titulaer1965,
  title = {Correlation Functions for Coherent Fields},
  author = {Titulaer, U. M. and Glauber, R. J.},
  journal = {Phys. Rev.},
  volume = {140},
  issue = {3B},
  pages = {B676--B682},
  numpages = {0},
  year = {1965},
  month = {Nov},
  publisher = {American Physical Society},
  doi = {10.1103/PhysRev.140.B676},
  url = {https://link.aps.org/doi/10.1103/PhysRev.140.B676}
}

@article{Za,
  title = {Properties of the Generalized Coherent State},
  author = {Bialynicka---Birula, Z.},
  journal = {Phys. Rev.},
  volume = {173},
  issue = {5},
  pages = {1207--1209},
  numpages = {0},
  year = {1968},
  month = {Sep},
  publisher = {American Physical Society},
  doi = {10.1103/PhysRev.173.1207},
  url = {https://link.aps.org/doi/10.1103/PhysRev.173.1207}
}

@article{Stoler1971,
  title = {Generalized Coherent States},
  author = {Stoler, David},
  journal = {Phys. Rev. D},
  volume = {4},
  issue = {8},
  pages = {2309--2312},
  numpages = {0},
  year = {1971},
  month = {Oct},
  publisher = {American Physical Society},
  doi = {10.1103/PhysRevD.4.2309},
  url = {https://link.aps.org/doi/10.1103/PhysRevD.4.2309}
}

@article{Dodonov1996cavity,
  title = {Generation and detection of photons in a cavity with a resonantly oscillating boundary},
  author = {Dodonov, V. V. and Klimov, A. B.},
  journal = {Phys. Rev. A},
  volume = {53},
  issue = {4},
  pages = {2664--2682},
  numpages = {0},
  year = {1996},
  month = {Apr},
  publisher = {American Physical Society},
  doi = {10.1103/PhysRevA.53.2664},
  url = {https://link.aps.org/doi/10.1103/PhysRevA.53.2664}
}

@article{Dodonov1995,
  title = {Even and odd coherent states for multimode parametric systems},
  author = {Dodonov, V. V. and Man'ko, V. I. and Nikonov, D. E.},
  journal = {Phys. Rev. A},
  volume = {51},
  issue = {4},
  pages = {3328--3336},
  numpages = {0},
  year = {1995},
  month = {Apr},
  publisher = {American Physical Society},
  doi = {10.1103/PhysRevA.51.3328},
  url = {https://link.aps.org/doi/10.1103/PhysRevA.51.3328}
}

@article{Monroe1996,
  author  = {Monroe, C. and Meekhof, D. M. and King, B. E. and Wineland, D. J.},
  title   = {A ``Schr{\"o}dinger Cat'' Superposition State of an Atom},
  journal = {Science},
  year    = {1996},
  month   = may,
  volume  = {272},
  number  = {5265},
  pages   = {1131--1136},
  doi     = {10.1126/science.272.5265.1131},
  pmid    = {8662445}
}

@article{Vlastakis2013,
author = {Brian Vlastakis  and Gerhard Kirchmair  and Zaki Leghtas  and Simon E. Nigg  and Luigi Frunzio  and S. M. Girvin  and Mazyar Mirrahimi  and M. H. Devoret  and R. J. Schoelkopf },
title = {Deterministically Encoding Quantum Information Using 100-Photon Schrödinger Cat States},
journal = {Science},
volume = {342},
number = {6158},
pages = {607-610},
year = {2013},
doi = {https://www.science.org/doi/abs/10.1126/science.1243289}}

@article{pbb,
  author = {M. Tse and others},
  title = {Quantum-Enhanced Advanced LIGO Detectors in the Era of Gravitational-Wave Astronomy},
  collaboration = {LIGO Collaboration},
  journal = {Phys. Rev. Lett.},
  volume = {123},
  issue = {23},
  pages = {231107},
  numpages = {8},
  year = {2019},
  month = {Dec},
  publisher = {American Physical Society},
  doi = {10.1103/PhysRevLett.123.231107},
  url = {https://link.aps.org/doi/10.1103/PhysRevLett.123.231107}
}

@article{paa,
  author = {F. Acernese and others},
  title = {Increasing the Astrophysical Reach of the Advanced Virgo Detector via the Application of Squeezed Vacuum States of Light},
  collaboration = {Virgo Collaboration},
  journal = {Phys. Rev. Lett.},
  volume = {123},
  issue = {23},
  pages = {231108},
  numpages = {10},
  year = {2019},
  month = {Dec},
  publisher = {American Physical Society},
  doi = {10.1103/PhysRevLett.123.231108},
  url = {https://link.aps.org/doi/10.1103/PhysRevLett.123.231108}
}

@article{Lewis1967a,
  title = {Classical and Quantum Systems with Time-Dependent Harmonic-Oscillator-Type Hamiltonians},
  author = {Lewis, H. R.},
  journal = {Phys. Rev. Lett.},
  volume = {18},
  issue = {15},
  pages = {636},
  numpages = {0},
  year = {1967},
  month = {Apr},
  publisher = {American Physical Society},
  doi = {10.1103/PhysRevLett.18.636.2},
  url = {https://link.aps.org/doi/10.1103/PhysRevLett.18.636.2}
}

@article{Malkin1970a,
title = {Coherent states and excitation of N-dimensional non-stationary forced oscillator},
journal = {Phys. Lett. A},
volume = {32},
number = {4},
pages = {243-244},
year = {1970},
issn = {0375-9601},
doi = {https://doi.org/10.1016/0375-9601(70)90301-4},
url = {https://www.sciencedirect.com/science/article/pii/0375960170903014},
author = {I.A. Malkin and V.I. Man'ko}
}

@article{Sivakumar1999,
doi = {10.1088/0305-4470/32/18/317},
year = {1999},
month = {may},
publisher = {},
volume = {32},
number = {18},
pages = {3441},
author = {S Sivakumar},
title = {Photon-added 
coherent states as nonlinear coherent states},
journal = {J. Phys. A: Math. Gen.}
}

@article{Hartley1982,
  title = {Coherent states for the time-dependent harmonic oscillator},
  author = {Hartley, John G. and Ray, John R.},
  journal = {Phys. Rev. D},
  volume = {25},
  issue = {2},
  pages = {382--386},
  numpages = {0},
  year = {1982},
  month = {Jan},
  publisher = {American Physical Society},
  doi = {10.1103/PhysRevD.25.382},
  url = {https://link.aps.org/doi/10.1103/PhysRevD.25.382}
}

@article{Brauer2025,
  title = {Generalized squeezing as a witness of various quantum properties},
  author = {Br\"auer, \ifmmode \check{S}\else \v{S}\fi{}imon and Opatrn\'y, Tom\'a\ifmmode \check{s}\else \v{s}\fi{} and Marek, Petr},
  journal = {Phys. Rev. Res.},
  volume = {7},
  issue = {3},
  pages = {033176},
  numpages = {9},
  year = {2025},
  month = {Aug},
  publisher = {American Physical Society},
  doi = {10.1103/9cxn-t1vf},
  url = {https://link.aps.org/doi/10.1103/9cxn-t1vf}
}

@article{Dodonov1976,
title = {Coherent states and Green functions of relativistic quadratic systems},
journal = {Phys. A: Stat. Mech. Appl},
volume = {82},
number = {1},
pages = {113-133},
year = {1976},
issn = {0378-4371},
url = {https://www.sciencedirect.com/science/article/pii/0378437176900947},
author = {V.V. Dodonov and I.A. Malkin and V.I. Man'ko}
}

@article{Dodonov1975,
  author  = {Dodonov, V. V. and Malkin, I. A. and Man'ko, V. I.},
  title   = {Integrals of the Motion, Green Functions, and Coherent States of Dynamical Systems},
  journal = {Int. J. Theor. Phys.},
  volume  = {14},
  pages   = {37--54},
  year    = {1975},
  doi     = {10.1007/BF01807990},
  url     = {https://doi.org/10.1007/BF01807990}
}

@book{Dodonov1989,
  author    = {Dodonov, Viktor V. and Man'ko, Vladimir I.},
  title     = {Invariants and the Evolution of Nonstationary Quantum Systems},
  series    = {Proceedings of the Lebedev Physics Institute},
  volume    = {183},
  publisher = {Nova Science Publishers},
  address   = {Commack, NY, USA},
  year      = {1989},
  isbn      = {978-0941743402}
}

@inproceedings{Manko1991,
  author     = {Man'ko, Vladimir I.},
  title     = {Nonstationary oscillator in quantum mechanics},
  booktitle = {Symmetries in Physics: Proceedings of the International Symposium Held in Honor of Professor Marcos Moshinsky at Cocoyoc, Morelos, M{\'e}xico, June 3--7, 1991},
  editor     = {Frank, Alejandro and Wolf, Kurt Bernardo},
  publisher = {Springer-Verlag},
  address   = {Berlin, Heidelberg},
  year      = {1992},
  pages     = {311--324},
  doi       = {10.1007/978-3-642-77284-9_20},
  isbn      = {978-3-642-77284-9},
  series    = {Springer Series in Nuclear and Particle Physics}
}

@article{Malkin1970b,
  title = {Coherent States and Transition Probabilities in a Time-Dependent Electromagnetic Field},
  author = {Malkin, I. A. and Man'ko, V. I. and Trifonov, D. A.},
  journal = {Phys. Rev. D},
  volume = {2},
  issue = {8},
  pages = {1371--1385},
  numpages = {0},
  year = {1970},
  month = {Oct},
  publisher = {American Physical Society},
  doi = {10.1103/PhysRevD.2.1371},
  url = {https://link.aps.org/doi/10.1103/PhysRevD.2.1371}
}

@article{Li2023,
title = {Optomechanical Schrödinger cat states in a cavity Bose-Einstein condensate},
journal = {Fundamental Research},
volume = {3},
number = {1},
pages = {15-20},
year = {2023},
issn = {2667-3258},
url = {https://www.sciencedirect.com/science/article/pii/S2667325822002886},
author = {Baijun Li and Wei Qin and Ya-Feng Jiao and Cui-Lu Zhai and Xun-Wei Xu and Le-Man Kuang and Hui Jing}
}

@article{Ansari1996,
title = {Time-dependent squeezing and photon anti-bunching in squeezed even and odd coherent states},
journal = {Phys. Lett. A},
volume = {223},
number = {1},
pages = {31-36},
year = {1996},
issn = {0375-9601},
doi = {https://doi.org/10.1016/S0375-9601(96)00701-3},
url = {https://www.sciencedirect.com/science/article/pii/S0375960196007013},
author = {Nadeem A. Ansari and V.I. Man'ko}
}

@article{Castanos1997,
  title = {Schr\"odinger-cat states in Paul traps},
  author = {Casta\~nos, O. and J\'auregui, R. and L\'opez-Pe\~na, R. and Recamier, J. and Man'ko, V. I.},
  journal = {Phys. Rev. A},
  volume = {55},
  issue = {2},
  pages = {1208--1216},
  numpages = {0},
  year = {1997},
  month = {Feb},
  publisher = {American Physical Society},
  doi = {10.1103/PhysRevA.55.1208},
  url = {https://link.aps.org/doi/10.1103/PhysRevA.55.1208}
}

@article{Paul1990,
  title = {Electromagnetic traps for charged and neutral particles},
  author = {Paul, Wolfgang},
  journal = {Rev. Mod. Phys.},
  volume = {62},
  issue = {3},
  pages = {531--540},
  numpages = {0},
  year = {1990},
  month = {Jul},
  publisher = {American Physical Society},
  doi = {10.1103/RevModPhys.62.531},
  url = {https://link.aps.org/doi/10.1103/RevModPhys.62.531}
}

@article{Dodonov1974,
title = {Even and odd coherent states and excitations of a singular oscillator},
journal = {Physica},
volume = {72},
number = {3},
pages = {597-615},
year = {1974},
issn = {0031-8914},
doi = {https://doi.org/10.1016/0031-8914(74)90215-8},
url = {https://www.sciencedirect.com/science/article/pii/0031891474902158},
author = {V.V. Dodonov and I.A. Malkin and V.I. Man'ko}
}

@book{GerryKnight2023,
  author = {Gerry, C. C. and Knight, P. L.},
  title = {Introductory Quantum Optics},
  edition = {2},
  publisher = {Cambridge University Press},
  address = {Cambridge},
  year = {2023},
  url = {https://www.cambridge.org/highereducation/books/introductory-quantum-optics/FE693BC6459D0E6B48EFC5307665D054}
}

@misc{Santiago2025,
  author = {Jhordan Santiago},
  title = {Higher-order nonclassicality criteria for photon-subtracted and photon-added states via the normalization constant},
  year = {2025},
  eprint = {2511.21801},
  archivePrefix = {arXiv},
  primaryClass = {quant-ph}
}

@article{Hillery1987a,
  title = {Amplitude-squared squeezing of the electromagnetic field},
  author = {Hillery, Mark},
  journal = {Phys. Rev. A},
  volume = {36},
  issue = {8},
  pages = {3796--3802},
  numpages = {0},
  year = {1987},
  month = {Oct},
  publisher = {American Physical Society},
  doi = {10.1103/PhysRevA.36.3796},
  url = {https://link.aps.org/doi/10.1103/PhysRevA.36.3796}
}

@article{Hillery1987b,
title = {Squeezing of the square of the field amplitude in second harmonic generation},
journal = {Opt. Comm.},
volume = {62},
number = {2},
pages = {135-138},
year = {1987},
issn = {0030-4018},
doi = {https://doi.org/10.1016/0030-4018(87)90097-6},
author = {Mark Hillery}
}

@article{Yurke1986,
  title = {Generating quantum mechanical superpositions of macroscopically distinguishable states via amplitude dispersion},
  author = {Yurke, B. and Stoler, D.},
  journal = {Phys. Rev. Lett.},
  volume = {57},
  issue = {1},
  pages = {13--16},
  numpages = {0},
  year = {1986},
  month = {Jul},
  publisher = {American Physical Society},
  doi = {10.1103/PhysRevLett.57.13},
  url = {https://link.aps.org/doi/10.1103/PhysRevLett.57.13}
}

@article{Agarwal1991,
  title = {Nonclassical properties of states generated by the excitations on a coherent state},
  author = {Agarwal, G. S. and Tara, K.},
  journal = {Phys. Rev. A},
  volume = {43},
  issue = {1},
  pages = {492--497},
  numpages = {0},
  year = {1991},
  month = {Jan},
  publisher = {American Physical Society},
  doi = {10.1103/PhysRevA.43.492},
  url = {https://link.aps.org/doi/10.1103/PhysRevA.43.492}
}

@article{Dodonov1996excited,
doi = {10.1088/1355-5111/8/3/006},
url = {https://doi.org/10.1088/1355-5111/8/3/006},
year = {1996},
month = {jun},
publisher = {},
volume = {8},
number = {3},
pages = {413},
author = {Dodonov {et al.}, V. V.},
title = {Non-classical properties of states generated by the excitations of even/odd coherent states of light},
journal = {Quantum Semiclass. Opt. }}

@article{Gerry1997,
  author  = {Christopher C. Gerry and Peter L. Knight},
  title   = {Quantum superpositions and Schrödinger cat states in quantum optics},
  journal = {Am. J. Phys.},
  volume  = {65},
  pages   = {964--974},
  year    = {1997},
  doi     = {10.1119/1.18698}
}

@book{Gradshteyn2014,
  author = {Gradshteyn, I. S. and Ryzhik, I. M.},
  title = {Table of Integrals, Series, and Products},
  editor = {Zwillinger, D. and Moll, V.},
  year = {2014},
  publisher = {Academic Press},
  location = {Oxford}
}

@article{Fano1947,
  title = {Ionization Yield of Radiations. II. The Fluctuations of the Number of Ions},
  author = {Fano, U.},
  journal = {Phys. Rev.},
  volume = {72},
  issue = {1},
  pages = {26--29},
  numpages = {0},
  year = {1947},
  month = {Jul},
  publisher = {American Physical Society},
  doi = {10.1103/PhysRev.72.26},
  url = {https://link.aps.org/doi/10.1103/PhysRev.72.26}
}

@article{Mandel1979,
author = {L. Mandel},
journal = {Opt. Lett.},
number = {7},
pages = {205--207},
publisher = {Optica Publishing Group},
title = {Sub-Poissonian photon statistics in resonance fluorescence},
volume = {4},
month = {Jul},
year = {1979},
url = {https://opg.optica.org/ol/abstract.cfm?URI=ol-4-7-205},
    doi = {10.1364/OL.4.000205}}

@article{Agarwal1970,
  title = {Calculus for Functions of Noncommuting Operators and General Phase-Space Methods in Quantum Mechanics. I. Mapping Theorems and Ordering of Functions of Noncommuting Operators},
  author = {Agarwal, G. S. and Wolf, E.},
  journal = {Phys. Rev. D},
  volume = {2},
  issue = {10},
  pages = {2161--2186},
  numpages = {0},
  year = {1970},
  month = {Nov},
  publisher = {American Physical Society},
  doi = {10.1103/PhysRevD.2.2161},
  url = {https://link.aps.org/doi/10.1103/PhysRevD.2.2161}
}

@article{Kenfack2004,
doi = {10.1088/1464-4266/6/10/003},
url = {https://doi.org/10.1088/1464-4266/6/10/003},
year = {2004},
month = {aug},
publisher = {},
volume = {6},
number = {10},
pages = {396},
author = {Anatole Kenfack and Karol Życzkowski},
title = {Negativity of the Wigner function as an indicator of non-classicality},
journal = {J. Opt. B: Quantum Semiclass. Opt.}}

@article{Zavatta2004,
author = {Alessandro Zavatta  and Silvia Viciani  and Marco Bellini },
title = {Quantum-to-Classical Transition with Single-Photon-Added Coherent States of Light},
journal = {Science},
volume = {306},
number = {5696},
pages = {660-662},
year = {2004},
doi = {10.1126/science.1103190}}

@article{Dodonov1998,
  title = {Dynamical squeezing of photon-added coherent states},
  author = {Dodonov, V. V. and Marchiolli, M. A. and Korennoy, Ya. A. and Man'ko, V. I. and Moukhin, Y. A.},
  journal = {Phys. Rev. A},
  volume = {58},
  issue = {5},
  pages = {4087--4094},
  numpages = {0},
  year = {1998},
  month = {Nov},
  publisher = {American Physical Society},
  doi = {10.1103/PhysRevA.58.4087},
  url = {https://link.aps.org/doi/10.1103/PhysRevA.58.4087}
}

@article{Santiago2026,
  title = {Nonclassicality of multiphoton-added cat states},
  volume = {113},
  ISSN = {2469-9934},
  doi = {http://dx.doi.org/10.1103/6lz4-gzkf},
  number = {4},
  journal = {Phys. Rev. A},
  publisher = {American Physical Society (APS)},
  author = {Santiago,  Jhordan and Steindl,  Petr},
  year = {2026},
  month = Apr 
}

@article{Lewis1969,
  author  = {H. R. Lewis, Jr. and W. B. Riesenfeld},
  title   = {An Exact Quantum Theory of the Time-Dependent Harmonic Oscillator and of a Charged Particle in a Time-Dependent Electromagnetic Field},
  doi={https://doi.org/10.1063/1.1664991},
  journal = {J. Math. Phys.},
  volume  = {10},
  pages   = {1458},
  year    = {1969}
}

@article{Schleich1987,
  author  = {W. Schleich and J. A. Wheeler},
  title   = {Oscillations in photon distribution of squeezed states and interference in phase space},
  journal = {Nature},
  volume  = {326},
  pages   = {574},
  year    = {1987},
  doi={https://doi.org/10.1038/326574a0

}
}

@book{Gardiner2004,
  author    = {C. W. Gardiner and P. Zoller},
  title     = {Quantum Noise},
  edition   = {3},
  publisher = {Springer},
  address   = {Berlin},
  year      = {2004}
}

@article{Deleglise2008,
  author = {Del{\'e}glise, S. and Dotsenko, I. and Sayrin, C. and Bernu, J. and Brune, M. and Raimond, J.-M. and Haroche, S.},
  title = {Reconstruction of non-classical cavity field states with snapshots of their decoherence},
  journal = {Nature}, volume = {455}, pages = {510--514}, year = {2008},
  doi = {10.1038/nature07288}
}

@article{Cialdi2021,
  author = {Cialdi, Simone and Suerra, Edoardo and Paris, Matteo G. A. and Olivares, Stefano},
  title = {Technique for active stabilization of the relative phase between seed and pump in an optical parametric oscillator},
  journal = {Phys. Rev. A},
  volume = {104}, pages = {053706}, year = {2021},
  doi = {10.1103/PhysRevA.104.053706}
}

\end{document}